\documentclass[11pt,a4paper]{article}
\usepackage{mathrsfs,mathtools}

\PassOptionsToPackage{pagebackref}{hyperref}

\usepackage[T1]{fontenc}
\usepackage[utf8]{inputenc}
\usepackage{jheppub}
\usepackage{jheppub}
\hypersetup{linktoc=all}

\usepackage{amsfonts,amssymb,amsmath,esint}
\usepackage{physics}
\usepackage{xcolor}
\usepackage{orcidlink}
\usepackage{etoolbox}
\usepackage{textcomp}
\usepackage{capt-of}
\usepackage{bbm}

\usepackage{tikz,pgfplots}
\usepackage{tikz-3dplot}
\usetikzlibrary{arrows,shapes.misc}
\usetikzlibrary{decorations.markings}
\usetikzlibrary{decorations.pathmorphing}
\usetikzlibrary{backgrounds,automata}
\pgfplotsset{compat=newest}

\renewcommand*{\backref}[1]{}
\renewcommand*{\backrefalt}[4]{%
    \ifcase#1%
    \or\space(Cited on p.~#2.)%
    \else\space(Cited on pp.~#2.)%
    \fi
}

\makeatletter

\patchcmd{\NAT@citexnum}
{\let\NAT@last@num\NAT@num}
{\phantomsection
    \Hy@backout{\@citeb\@extra@b@citeb}%
    \let\NAT@last@num\NAT@num}
{}{}

\patchcmd{\maketitle}{\@fpheader}{}{}{}

\makeatother

\newcommand*\xbar[1]{%
	\hbox{%
		\vbox{%
			\hrule height 0.5pt % The actual bar
			\kern0.3ex%         % Distance between bar and symbol
			\hbox{%
				\kern-0.0em%      % Shortening on the left side
				\ensuremath{#1}%
				\kern-0.0em%      % Shortening on the right side
			}%
		}%
	}%
}

\usepackage{amsfonts}

\usepackage{bbm}

\newcommand{\be}{\begin{equation}}
	\newcommand{\ee}{\end{equation}}
\newcommand{\bea}{\begin{eqnarray}}
	\newcommand{\eea}{\end{eqnarray}}

\def\cR{\mathcal{R}}

\def\cT{\mathcal{T}}

\newcommand{\vp}{\varphi}
\newcommand{\avg}[1]{\left\langle #1 \right\rangle}
\newcommand{\SO}{\mathrm{SO}}

\title{Conformal reconstructions of scalar-tensor gravity}

\author[a]{Luis Guajardo\,\orcidlink{0000-0001-7591-7233},}
\author[b,c]{Kristiansen Lara\,\orcidlink{0000-0002-4480-1964},}
\author[d]{and Francisco Reyes\,\orcidlink{0000-0001-8324-7102}}

\affiliation[a]{Instituto de Matem\'atica, F\'isica y Estad\'istica, Facultad de Ingenier\'ia y Negocios, Universidad de las Am\'ericas, Sede Concepci\'on, Avenida Jorge Alessandri Rodríguez 1160, 4090940, Chile}

\affiliation[b]{Centro de Estudios Cient\'ificos (CECs), Av. Arturo Prat 514, Valdivia, Chile}

\affiliation[c]{Facultad de Ingenier\'ia, Universidad San Sebasti\'an, sede Valdivia, General Lagos 1163, Valdivia 5110693, Chile}

\affiliation[d]{Departamento de F\'isica, Universidad de Santiago de Chile, Av. V\'ictor Jara 3493, Santiago, Chile}

\emailAdd{luis.guajardo.r@gmail.com}
\emailAdd{klarad@cecs.cl}
\emailAdd{francisco.reyes.z@usach.cl}

\preprint{\today}

\abstract{
We investigate the reconstruction of scalar-tensor theories from signed combinations of Einstein--Hilbert actions evaluated on conformally related metrics. In arbitrary spacetime dimension \(D>2\), we formulate the two-copy reconstruction as a geometric problem in an auxiliary field space endowed with an indefinite metric. We unveil an underlying \(\mathrm{SO}(1,1)\) structure that allows us to classify the admissible self-interaction potentials in the Einstein and conformally coupled Jordan frames. In the latter, we establish a rigidity result that requires the conformal compensators to be affine functions of the scalar field, thereby providing a geometric derivation of the known (super-)renormalizable family of scalar potentials. In three dimensions, extending the composite Chern–Simons construction for scalar-tensor gravity, we recover the thermodynamic properties of a rotating hairy black hole and its associated gravitational soliton. We further establish their modular relation directly at the level of the gauge connections, consistently reproducing the black hole entropy through a Cardy-like formula. Finally, we show how the inclusion of additional Einstein–Hilbert copies relaxes the two-copy rigidity, allowing for the reconstruction of free and massive Klein--Gordon scalar field actions.
} 

\makeatother

\begin{document}

\maketitle

\section{Introduction\label{sec:intro}}

Field redefinitions play a central role in theoretical physics. They allow us to reorganize the degrees of freedom of a theory, reveal structures that are not manifest in a particular parametrization, and relate apparently different descriptions of the same dynamics. 
	
In gravitational physics, conformal transformations provide a particularly useful class of field redefinitions. In scalar-tensor theories, for instance, the conformal factor can be chosen to depend on the scalar field, thereby allowing for a redistribution of the interactions between the gravitational and scalar sectors. In particular, a suitable conformal rescaling of the metric can remove nonminimal curvature couplings at the expense of modifying the scalar kinetic and potential terms. The relation between the Jordan and Einstein frames is a familiar example~\cite{Brans:1961sx, Faraoni:1998qx}.

The literature is vast. Black holes with conformally coupled scalar fields have been studied
in four~\cite{Bocharova:1970,Bekenstein:1974sf,Winstanley:2002jt,Dotti:2007cp,Tomikawa:2016dqz,Ortaggio:2024afv}, higher~\cite{Radu:2005bp}, and three dimensions~\cite{Martinez:1996gn,Cardenas:2014kaa,Cisterna:2023qhh}. The three-dimensional setting also admits black holes with minimally coupled scalar hair and relaxed asymptotic conditions~\cite{Henneaux:2002wm}. Additional matter fields give rise to electrically charged, axionic and meronic configurations~\cite{Martinez:2005di,Anabalon:2009qt,Bardoux:2012tr,Cisterna:2018hzf,Zou:2019ays,Aviles:2026fsf,Ayon-Beato:2024vph}. Stationary and axisymmetric solutions, including accelerating and NUT-charged geometries, have also been investigated~\cite{Astorino:2013sfa,Bardoux:2013swa,Astorino:2014mda,Bhattacharya:2013hvm}. Higher-curvature generalizations include black hole solutions~\cite{Zou:2020rlv,Karakasis:2021rpn,Cisterna:2021xxq,Herrera:2017ztd} and conformal scalar couplings to higher-curvature invariants~\cite{Oliva:2011np,Giribet:2014bva,Giribet:2014fla,Chernicoff:2016qrc,Chernicoff:2016jsu,Chernicoff:2016uvq}. Related scalar-tensor constructions arise in Horndeski theories and regularized four-dimensional Gauss--Bonnet models~\cite{Babichev:2023dhs,Fernandes:2022zrq,Hennigar:2020lsl}. In the first-order formalism, conformally coupled scalars can also	source nontrivial torsion, as shown in \cite{Aviles:2024muk}.

Time-dependent solutions have also been investigated in connection 
with black hole formation~\cite{Aviles:2018vnf} and Vaidya-like 
geometries~\cite{Hassaine:2023paj}. Stealth configurations have 
been studied in Lovelock gravity~\cite{Babichev:2023rhn} and in 
the context of non-Noetherian conformal 
contributions~\cite{Ayon-Beato:2024xgp}.

The relevance of conformally coupled scalar fields extends well 
beyond black hole physics, encompassing Lorentzian wormholes 
and black bounces~\cite{Barrientos:2022avi,Babichev:2022awg,
Barcelo:1999hq,Barcelo:2000zf}, Euclidean wormholes and 
instantons~\cite{Halliwell:1989ky,Canfora:2025gwm}, and a 
variety of cosmological scenarios. The latter include exact 
and nonsingular solutions~\cite{Abreu:1994fd,Bayin:1994nz}, 
inflationary models~\cite{Kofman:2007tr,Buck:2010sv}, and 
anisotropic cosmologies~\cite{Kamenshchik:2017ojc}. Connections 
between static and cosmological solutions~\cite{Kamenshchik:2018crp}, 
as well as the thermodynamics of FLRW  spacetimes~\cite{Abdusattar:2024alq}, have also been explored.

In this context, two complementary observations motivate the present work.

The first establishes a connection between gravitational and scalar-tensor theories through conformal 
transformations~\cite{Deser:1970hs,Anastasiou:2023sco}. The underlying idea is that a scalar-tensor action can be understood as the Weyl  uplift of a purely metric seed action, with the scalar field entering through a conformal rescaling of the metric. When applied to the Einstein--Hilbert action in $D$ dimensions, this construction reproduces the action of a conformally coupled scalar field, including its conformally invariant self-interaction. From this perspective, General Relativity coupled to a conformal scalar (GR+CCSF) can be decomposed as the difference of two Einstein--Hilbert actions evaluated on conformally related metrics, one describing the gravitational sector and the other encoding the scalar sector.

A complementary observation comes from three-dimensional gravity, where GR admits a Chern--Simons (CS) formulation~\cite{Achucarro:1986uwr,Witten:1988hc}. For a negative cosmological constant, the Lie-algebra isomorphism $\mathfrak{so}(2,2)\cong\mathfrak{sl}(2,\mathbb{R})\oplus\mathfrak{sl}(2,\mathbb{R})$ allows the Einstein--Hilbert action to be expressed as the difference of two CS actions. Notably, certain scalar-tensor models, including those supporting the conformally coupled Mart\'inez--Zanelli black hole~\cite{Martinez:1996gn} and the minimally coupled Henneaux--Martínez--Troncoso--Zanelli solution~\cite{Henneaux:2002wm}, also admit a CS formulation, as shown in \cite{Cardenas:2022jtz}. These formulations involve composite connections that are generally non-flat. More specifically, the vielbein in each gravitational copy is rescaled by a different scalar-dependent function. A suitable choice of these functions allows the difference of the corresponding CS actions to faithfully reproduce the full scalar-tensor action, including its self-interaction.

Taken together, these observations suggest that the underlying structure is not an intrinsically three-dimensional feature of the CS formulation. Rather, the CS description of \cite{Cardenas:2022jtz} can be understood as the three-dimensional realization of a more general geometric reconstruction, in which scalar-tensor interactions emerge from combinations of purely gravitational actions evaluated on conformally related metrics.

Building on this geometric interpretation, the aim of this work is to establish the scope of the above construction by characterizing the most general scalar-tensor theory that admits a two-copy Einstein--Hilbert representation in arbitrary $D>2$ dimensions. As we shall show below, the subtraction of the two gravitational actions naturally endows the field space of conformal compensators with an indefinite quadratic form, revealing an $\SO(1,1)$ structure underlying our reconstruction. Related structures have appeared in two-scalar models~\cite{Kallosh:2013hoa,Jackiw:2014koa} and, very recently, in the context of a correspondence between  Weyl rescalings and Lorentz boosts~\cite{Karamitsos:2026zfo}. 
In our case, however, this structure emerges directly from the decomposition into two gravitational actions, with the conformal factors being functions of a single scalar field.

Exploiting this field-space geometry, we establish a rigidity 
result for a normalized conformally coupled scalar: 
the conformal compensators must be affine functions of the 
scalar field. As a consequence of this rigidity result, the self-interaction potentials form a one-parameter family of deformations of the original conformal potential. For $D=3,4,6$, these are polynomial and incorporate lower-order powers of the scalar field alongside the conformal one, thereby recovering the super-renormalizable deformations discussed in Refs.~\cite{Anabalon:2012tu,Ayon-Beato:2015ada}.

Motivated by the above, we study the three-dimensional gauge-theoretical realization and assess its utility in black hole thermodynamics. In particular, the rotating hairy black hole~\cite{Ayon-Beato:2015ada} and its associated soliton can be described in terms of composite connections whose boundary terms, charges and holonomies encode their thermodynamic properties. Following the approach of Ref.~\cite{Cardenas:2022jtz}, we recover the mass, angular momentum, temperature and entropy. We also show that, both from the metric and CS frameworks, the Euclidean black hole is diffeomorphic to a thermal soliton background, rendering an $S$-modular transformation of a CFT~\cite{Correa:2010hf, Correa:2011dt}. This allows us to express the resulting entropy by means of a Cardy-like formula, in precise agreement with previous results obtained through Euclidean methods~\cite{BravoGaete:2017dso}.

Finally, we explore beyond a two-copy  reconstruction by allowing for a larger number of 
Einstein--Hilbert contributions. As concrete examples, we show that a three-copy reconstruction accommodates minimally coupled massless and massive scalar fields, illustrating how the enlarged field space broadens the class of scalar-tensor theories admitting a purely gravitational representation.
	
This paper is organized as follows. Section~\ref{sec:conformal} briefly reviews conformal transformations and the representation of gravity conformally coupled to a scalar as the difference of two Einstein--Hilbert actions. Section~\ref{sec:classification} develops the two-copy reconstruction and classification in arbitrary dimension, including the field-space geometry, rigidity and the interpretation of the super-renormalizable map (see Eq.~\eqref{eq:ABHMZ-complete} below). In Sec.~\ref{sec:superren} we construct the CS realization of the three-dimensional super-renormalizable theory and recover  the thermodynamic properties of the rotating black hole and its associated soliton. We establish their modular relation both geometrically and at the level of the composite gauge connections, reproduce the black hole entropy through a  Cardy-like formula, and show the corresponding modular relation between their on-shell Euclidean actions. Section~\ref{sec:morecopies} discusses the loss of rigidity for more than two copies and presents the minimally coupled case and the free scalar action as examples. Section~\ref{sec:discussion} summarizes our results and outlines further directions.

%=====================================================================

\section{Conformal transformations and scalar--tensor gravity\label{sec:conformal}}
%=====================================================================

Under a scaling $\hat g_{\mu\nu}=\Omega^2 g_{\mu\nu}$ in $D$ dimensions, the
scalar curvature transforms as~\cite{Faraoni:1998qx}
\begin{equation}
    \label{eq:Rhat}
    \hat R=\Omega^{-2}\Big[R-2(D-1)\,\Box\ln\Omega-(D-1)(D-2)\,g^{\mu\nu}\partial_\mu\ln\Omega\,\partial_\nu\ln\Omega\Big]\,.
\end{equation}
In scalar-tensor theories, the choice $\Omega=\Omega(\phi)$ can relate different scalar-tensor frames. In particular, by selecting $\Omega(\phi) = \phi^{\frac{2}{D-2}}$, i.e., $\hat g_{\mu\nu}=\phi^{\frac{4}{D-2}}g_{\mu\nu}$, any purely gravity action constructed with the metric $\hat{g}_{\mu\nu}$ produces a Weyl-invariant scalar--tensor theory~\cite{Anastasiou:2023sco}. For instance, the Einstein--Hilbert action with cosmological constant obeys
\begin{equation}
    \label{eq:uplift}
    \int \dd^Dx\sqrt{-\hat g}\,\big(\hat R-2\Lambda\big)
    = \int \dd^Dx\sqrt{-g}\,\Big(\phi^2R+c_D\,(\partial \phi)^2-2\Lambda\,\phi^{\frac{2D}{D-2}}\Big)\,,
\end{equation}
with $c_D=4(D-1)/(D-2)$. Here, equality is understood up to boundary terms. The right-hand side is a conformally coupled scalar, with its corresponding self-interaction. Consequently, General Relativity with cosmological constant conformally coupled to a self-interacting scalar $\phi$ can be realized as the difference of two Einstein--Hilbert actions,
    \begin{align}
        \label{eq:GRCCSF}
        I_{\rm GR+CCSF}[g,\phi]&=\int\dd^Dx\sqrt{-g}\left(\frac{R-2\Lambda}{2\kappa}
        -\frac12(\partial\phi)^2-\frac{\xi_D}{2}R\,\phi^2-\lambda\,\phi^{\frac{2D}{D-2}}\right)\nonumber\\
        &= \frac{1}{2\kappa}\int\dd^Dx\sqrt{-g}\,(R-2\Lambda)
        -\frac{1}{2\kappa}\int\dd^Dx\sqrt{-\hat g}\,(\hat R-2\hat\Lambda)\,,
    \end{align}
with $\hat g_{\mu\nu}=(\kappa\xi_D\phi^2)^{2/(D-2)}g_{\mu\nu}$, $\hat\Lambda=-\kappa\lambda\,(\kappa\xi_D)^{-D/(D-2)}$, and $\xi_D = 1/c_D$. The relative minus sign produces the conventional scalar kinetic term. For a constant scaling $\Omega$, GR is mapped to itself, provided a rescaling in the cosmological and Newton constants. 

It must be stressed that this is a representation in terms of composite metrics, not a theory of two independently varying gravitational metrics. In the next section, we will be interested in the case when the scalar-tensor model can be rewritten as a difference between two Einstein-Hilbert actions, both of them weighted with different conformal factors $\Omega_{\pm}(\phi)$.

%=====================================================================
\section{The two-copy classification}\label{sec:classification}
%=====================================================================

In this section, we provide a criteria to select scalar-tensor theories that can be written as the difference of two Einstein--Hilbert actions
\begin{align}
    \label{eq:twoEH}
    I[g,\phi]=I_{\rm EH}[\hat g^+;\Lambda_{+}]-I_{\rm EH}[\hat g^-;\Lambda_{-}]\,,
\end{align}
where
\begin{align}
    I_{\rm EH}[g;\Lambda]=\frac{1}{2\kappa}\int\dd^Dx\sqrt{-g}(R-2\Lambda)\,.
\end{align}
Motivated by the precise power that permit to create a Weyl-invariant theory, for each copy we introduce the change of variables $\Omega_{\pm}(\phi) = u^\frac{2}{D-2}_{\pm}(\phi)$, where $u_\pm\left(\phi\right)$ is an arbitrary function of the scalar field $\phi$, and then rewrite the conformal transformations in terms of $u$ as 
\begin{equation}
    \label{eq:twocopiesD}
    I[g,\phi]=\frac{1}{2\kappa}\int\dd^Dx\sqrt{-g}\,\big[Q(u)R+c_D Q(\partial u)-2W(u)\big]\,,
\end{equation}
with
\begin{subequations}
    \label{eq:Q}
    \begin{align}
    Q(u)&=u_{+}^2-u_{-}^2,\\
    Q(\partial u)&=\left(\partial u_+\right)^2-\left(\partial u_-\right)^2=g^{\mu\nu}(\partial_\mu u_{+}\partial_\nu u_{+}-\partial_\mu u_{-}\partial_\nu u_{-})\,,\\
    W(u)&=\Lambda_{+}u_{+}^{\frac{2D}{D-2}}-\Lambda_{-}u_{-}^{\frac{2D}{D-2}}\,.
    \label{eq:Wgeneral}
\end{align}
\end{subequations}
The curvature coupling and kinetic term in Eq.~\eqref{eq:twocopiesD} are invariant under constant $\SO(1,1)$ boosts in the $u = (u_{+},u_{-})$ field space, whereas $W$ generically is not. This group structure motivates to introduce a metric $\mathcal{G}_{AB}=\mathrm{diag}(1,-1)$ for the field space, with indices $A,B=\{+,-\}$, such that
\begin{equation}
    \langle u,v\rangle_\mathcal{G}:=\mathcal{G}_{AB}u^Av^B\,.
\end{equation}
One can check that for a generic matrix
\begin{align}
    M(\chi) = \begin{pmatrix}
        \cosh\chi & \sinh\chi \\
        \sinh\chi & \cosh\chi
    \end{pmatrix} \in \SO(1,1)\,,
\end{align}
with $\chi \in \mathbb{R}$
and $\bar{u} = M(\chi)u$, one has $Q(\partial\bar{u}) = g^{\mu\nu}\langle \partial_{\mu} u,\partial_{\nu} u\rangle_{\mathcal{G}}$, which satisfies $Q(\partial\bar{u})= Q(\partial u)$. Thus, for a single scalar field $\phi$, the chain rule allows us to express the latter as
\begin{equation}
    Q(\partial u) = (\partial \phi)^2\langle u_{\phi},u_{\phi}\rangle_{\mathcal{G}}\,,
\end{equation}
where $u_{\phi}$ denote derivatives with respect to $\phi$.

We stress that this is not (generically) a symmetry of the full action, but rather a field-space structure that we shall exploit. For a single physical scalar $\phi$, the pair $u(\phi)=(u_{+}(\phi),u_{-}(\phi))$ defines a smooth curve in the auxiliary field space. From this perspective, a scalar field redefinition amounts to a reparametrization of this curve. Similarly, a conformal transformation preserving the composite metrics is seen as a rescaling in this field space. 

In sum, a general two-derivative, single-scalar action
\begin{equation}
    \label{eq:generalST}
    I[g,\phi]=\frac{1}{2\kappa}\int\dd^Dx\sqrt{-g}\,[\mathcal{F}(\phi)R-\mathcal{Z}(\phi)(\partial\phi)^2-2\mathcal V(\phi)]\,,
\end{equation}
can be realized by Eq.~\eqref{eq:twoEH}, for constant $\Lambda_\pm$ if and only if the following matching conditions are satisfied,
\begin{equation}
    \label{eq:matching}
    \langle u,u\rangle_{\mathcal{G}} =\mathcal{F},\qquad \langle u_{\phi},u_{\phi}\rangle_{\mathcal{G}} =-\xi_D\mathcal{Z},\qquad W(u)=\mathcal V\,.
\end{equation}
The first two conditions constrain the geometry of the curve and the third one the potential.

Two important choices of frame make the rigidity of the two-copy construction particularly transparent. In the Einstein frame we use the dimensionless scalar $\phi$, normalized so that $\mathcal{F}=1$ and $\mathcal{Z}=\frac{1}{\xi_D}$. Then, the matching conditions are solved analytically by
\begin{equation}
    \label{eq:einsteintype}
    (u_{+},u_{-})=\left(\cosh(\phi-c),\sinh(\phi-c)\right)\,.
\end{equation}
The corresponding potential is $\mathcal{V}_c=\Lambda_{+}\cosh^{\frac{2D}{D-2}}(\phi-c)-\Lambda_{-}\sinh(\phi-c)^{\frac{2D}{D-2}}$. Note that, since $\mathcal{V}_c(\phi)=\mathcal{V}_0(\phi-c)$, the constant $c$ is a redundant parameter, in the sense that $(g,\psi)$ solves the theory with $c=0$ if and only if $(g,\psi+c)$ solves the theory with potential $\mathcal{V}_c$. In other words, $c$ is a choice for the location of the scalar vacuum. One can therefore set $c=0$ in this frame without loss of generality, recovering in three dimensions the family of potentials studied in the context of hairy black holes~\cite{Henneaux:2002wm}.

For the conformally coupled (Jordan) frame we normalize $\vp=\sqrt{\kappa\xi_D}\,\phi$ for simplicity. Standard normalization and the conventional curvature coupling imply
\begin{equation}
    \label{eq:jordanconds}
    \langle u,u\rangle_{\mathcal{G}} =1-\vp^2,\quad \langle u_\vp,u_\vp\rangle_{\mathcal{G}} =-1\,.
\end{equation}
In the following, we show that the functions $(u_{+}, u_{-})$ are affine lines with respect to $\vp$. Differentiating the first condition with respect to $\vp$, we obtain
\begin{align}
    \langle u,u_\vp \rangle_{\mathcal{G}}=-\vp\,.
\end{align}
An additional differentiation leads to $\langle u,u_{\vp\vp} \rangle_{\mathcal{G}} = 0$. Similarly, differentiating $\langle u_\vp,u_\vp \rangle_{\mathcal{G}} = -1$ yields to $\langle u_\vp,u_{\vp\vp} \rangle_{\mathcal{G}} =0$.

The Gram matrix of $u,u_\vp$,
\begin{align}
    G(u,u_\vp) = \begin{pmatrix}
        \langle u,u \rangle_{\mathcal{G}}  & \langle u,u_\vp \rangle_{\mathcal{G}}  \\
        \langle u_\vp,u \rangle_{\mathcal{G}} & 
        \langle u_\vp,u_\vp \rangle_{\mathcal{G}}  
    \end{pmatrix}\,,
\end{align} has determinant $-1$. Hence, $\{u,u_\vp\}$ form a basis of the two-dimensional field space. Since $u_{\vp\vp}$ is orthogonal to both $u$ and $u_\vp$, one has $u_{\vp\vp}=0$, and the result follows. Concretely, up to discrete signs, the field space in the Jordan frame has the form
\begin{equation}
    \label{eq:jordantype}
    \begin{pmatrix}
        u_{+}\\
        u_{-}
    \end{pmatrix} = M(-\chi) \begin{pmatrix}
        1 \\ \vp
    \end{pmatrix}\,,
\end{equation}
where $\chi$ is a constant. Interestingly, the parameter $\chi$ has consequences at the level of the action. Inserting Eq.~\eqref{eq:jordantype} into Eq.~\eqref{eq:twocopiesD} fixes the full nonderivative term to
\begin{equation}
    \label{eq:WD}
    \mathcal{V}_D(\vp)=\Lambda_{+}(\cosh\chi-\vp\sinh\chi)^{\frac{2D}{D-2}}-\Lambda_{-}(\vp \cosh\chi - \sinh\chi)^{\frac{2D}{D-2}}\,.
\end{equation}
For $D=3,4,6$, the self-interacting potential is a polynomial, with generically nonzero lower-power interactions. Thus, $\chi$ changes the potential in a fixed conformally coupled Jordan frame, but it cannot in general be absorbed by a scalar translation preserving Eq.~\eqref{eq:jordanconds}. For $\chi \neq 0$, the family~\eqref{eq:WD} contains self interactions defined in terms of powers which are equal or lower than the conformal one \cite{Anabalon:2012tu}. This is precisely the family generated from the conformal seed in Ref.~\cite{Ayon-Beato:2015ada}.

\subsection{Equivalence with the super-renormalizable map}

Our construction yields the super-renormalizable theory in a
different manner from that of Refs.~\cite{Anabalon:2012tu, Ayon-Beato:2015ada}.
While our approach relies on the geometry of the field space of the two functions $u_\pm$, the starting point of
Ref.~\cite{Ayon-Beato:2015ada} is GR+CCSF. To make our discussion self-contained, in \cite{Ayon-Beato:2015ada} the Jordan frame $(g,\Phi)$ is mapped to its super-renormalizable counterpart $(\bar{g},\bar{\Phi})$ through the following field redefinitions:
\begin{subequations}
\label{eq:ABHMZ-complete}
    \begin{equation}
        \label{eq:ABHMZ-metric}
        \bar{g}_{\mu\nu}
        = (1+a\sqrt{\kappa\xi_D}\Phi)^{\frac{4}{D-2}}
        g_{\mu\nu}\,,
    \end{equation}
where
\begin{equation}
        \label{eq:ABHMZ-scalar}
        \bar{\Phi}
        = \dfrac{1}{\sqrt{\kappa\xi_D}}
        \dfrac{\sqrt{\kappa\xi_D}\Phi+a}
        {1+a\sqrt{\kappa\xi_D}\Phi}\,,
    \end{equation}
\end{subequations}
with $a$ a constant satisfying $|a|<1$ ($1-a^2>0$).

To make the relation between both approaches explicit, it is convenient to introduce the dimensionless scalar fields
\begin{equation}
    x=\sqrt{\kappa\xi_D}\Phi,
    \qquad
    \bar{x}=\sqrt{\kappa\xi_D}\bar{\Phi}\,,
\end{equation} and work in the first order formalism with vielbeins $e^a=e^a_\mu\dd x^\mu$ and $\bar{e}^a=\bar{e}^a_\mu\dd x^\mu$ associated with the metrics $g_{\mu\nu}$ and $\bar{g}_{\mu\nu}$, respectively.
As discussed in the previous section, GR+CCSF admits a representation as the difference of two Einstein--Hilbert actions, using the field space $v(x)=(1,x)$. The vielbeins associated with each copy are therefore given by
\begin{equation}
    \label{eq:Jordan-vielbein}
    E^a_{+}=e^a\,,
    \quad
    E^a_{-}=x^{\frac{2}{D-2}}e^a\,.
\end{equation}
Similarly, for the super-renormalizable theory selected by
Eq.~\eqref{eq:jordantype}, the corresponding composite
vielbeins are
\begin{equation}
    \label{eq:SR-composite-vielbeins}
    \bar{E}^a_{\pm}=u_\pm(\bar{x})^{\frac{2}{D-2}}\bar{e}^a\,,
\end{equation}
where
\begin{align}
    u_+(\bar{x})
    &=\cosh\chi-\bar{x}\sinh\chi\,,
    \\
    u_-(\bar{x})
    &=\bar{x}\cosh\chi-\sinh\chi\,.
\end{align}
Introducing $a=\tanh\chi$, so that $1-a^2>0$,
the functions $u_{\pm}$ can be rewritten as
\begin{equation}
    \label{eq:u-SR}
    u_+(\bar{x})=\frac{1-a\bar{x}}{\sqrt{1-a^2}}\,,
    \quad
    u_-(\bar{x})=\frac{\bar{x}-a}{\sqrt{1-a^2}}\,
\end{equation}
To connect with the Jordan frame, we first identify
\begin{equation}
    \label{eq:Phi-redefinition}
    x=\frac{u_-}{u_+}
    =\frac{\bar{x}-a}{1-a\bar{x}}\,.
\end{equation}
This is useful for two things. On the one hand, the inverse transformation of \eqref{eq:Phi-redefinition} reads
\begin{equation}
    \bar{x}=\frac{x+a}{1+ax}\,,
\end{equation}
which is precisely the scalar transformation
\eqref{eq:ABHMZ-scalar}, expressed in terms of
dimensionless scalar fields. On the other hand, it allows us to rewrite the super-renormalizable frame in a Jordan-like manner. Indeed, note that the identification
\begin{align}
    \label{eq:vielbein-Jordan-to-SR}
    e^a  = u_{+}^{\frac{2}{D-2}}\bar{e}^a\,, 
\end{align} recovers Eq.~\eqref{eq:Jordan-vielbein}. Evaluating the functions $u_{\pm}$ \eqref{eq:u-SR} on the transformed scalar yields
\begin{equation}
    u_+=\frac{\sqrt{1-a^2}}{1+ax}\,,
    \quad
    u_-=\frac{x\sqrt{1-a^2}}{1+ax}\,,
\end{equation}
thus Eq.~\eqref{eq:vielbein-Jordan-to-SR} leads to
\begin{equation}
    \label{eq:compensating-Weyl}
    \bar{e}^a 
    =\frac{(1+ax)^{\frac{2}{D-2}}}{(1-a^2)^{\frac{1}{D-2}}} e^a\,.
\end{equation}
This transformation differs from the metric transformation of Ref.~\cite{Ayon-Beato:2015ada} only by a constant homothecy. Supplementing
Eq.~\eqref{eq:compensating-Weyl} with a constant rescaling
by $(1-a^2)^{\frac{1}{D-2}}$, one recovers
\begin{equation}
    \label{eq:ABHMZ-vielbein-metric}
    \bar{e}^a=(1+ax)^{\frac{2}{D-2}}e^a,
\end{equation}
so
\begin{align*}
    \bar{g}_{\mu\nu}=\eta_{ab}\bar{e}^a\bar{e}^b=(1+ax)^{\frac{4}{D-2}}\eta_{ab}e^ae^b= (1+ax)^{\frac{4}{D-2}}g_{\mu\nu}\,,
\end{align*}
which is the metric transformation
\eqref{eq:ABHMZ-metric}.

Remarkably, while the metrics are related by a  scalar-dependent conformal transformation, the corresponding  composite vielbeins differ only by a constant factor. In this regard, the last rescaling is not innocuous: the absorption of the constant factor $(1-a^2)^{\frac{1}{D-2}}$ in \eqref{eq:ABHMZ-vielbein-metric} induces a homothecy on both composite vielbeins. More precisely, after the rescaling one has
\begin{equation}
    \label{eq:composite-vielbein-relation}
    \bar{E}^a_\pm=(1-a^2)^{\frac{1}{D-2}}E^a_\pm\,.
\end{equation}
Consequently, the composite metrics satisfy
\begin{equation}
    \bar{g}_{\mu\nu}^{\pm}
    =(1-a^2)^{\frac{2}{D-2}}g_{\mu\nu}^{\pm}\,.
\end{equation}
Under this constant scaling, the Einstein--Hilbert action of each copy transforms as
\begin{equation}
    I_{\rm EH}[\bar{g}^{\pm};\bar{\Lambda}_\pm]
    =(1-a^2)I_{\rm EH}[g^{\pm};\Lambda_\pm]\,,
\end{equation}
provided that the cosmological constants are related by
\begin{equation}
    \label{eq:Lambda-map}
    \bar{\Lambda}_\pm
    =(1-a^2)^{-\frac{2}{D-2}}\Lambda_\pm\,.
\end{equation}
It follows that
\begin{equation}
    \label{eq:actionmap}
    \bar{I}[\bar{g},\bar{x}]=(1-a^2)I[g,x]\,,
\end{equation}
thus recovering the action relation established in Ref.~\cite{Ayon-Beato:2015ada} directly from the
two-copy construction.

Using a geometric structure based in an indefinite quadratic form on $\SO(1,1)$, we established that the most general scalar-tensor action compatible with the conformally coupled normalization is the super-renormalizable frame. Furthermore, we reconstructed the field redefinitions \eqref{eq:ABHMZ-complete} exploiting the properties of the field space spanned by the conformal factors. 

In three dimensions, the Einstein--Hilbert action admits a CS formulation~\cite{Achucarro:1986uwr, Witten:1988hc}. Furthermore, as elaborated in \cite{Cardenas:2022jtz}, GR+CCSF can also be cast as a difference of CS actions, but using modified connections instead. Our two-copy construction therefore provides the natural possibility to realize the super-renormalizable theory in terms of composite gauge connections. As we shall see in the next section, this reformulation allows us to recover the conserved charges, holonomies, black hole entropy and soliton mass directly from the CS description.

%=====================================================================
\section{Chern--Simons realization and black hole thermodynamics}\label{sec:superren}
%=====================================================================

In the previous section we saw that a modification of the vielbein with a conformal factor, namely $E^a \equiv \Omega(\phi) e^a$, is equivalent to a conformal transformation of the metric. This connection explains in simple terms why a conformal transformation of the Einstein--Hilbert action in \eqref{eq:uplift}, and therefore GR+CCSF \eqref{eq:GRCCSF}, can also be cast in a CS prescription with modified connections~\cite{Cardenas:2022jtz}. We use this insight to describe the super-renormalizable theory in a CS prescription, testing its usefulness for black hole thermodynamics.

\subsection{Composite Chern--Simons connections}

Following Ref.~\cite{Cardenas:2022jtz}, we consider two copies of the $\mathfrak{so}(2,2)$ algebra
\begin{equation}
    \label{eq:algebra}
    [J^\pm_a,J^\pm_b]=\epsilon_{abc}J_\pm^c\,,\quad [J^\pm_a,P^\pm_b]=\epsilon_{abc}P_\pm^c\,,\quad
    [P^\pm_a,P^\pm_b]=-\Lambda_\pm\,\epsilon_{abc}J_\pm^c\,,\quad \Lambda_\pm<0\,.
\end{equation}
The invariant bilinear form is $\avg{J^\pm_a,P^\pm_b}=\eta_{ab}$, with $\avg{J^\pm_a,J^\pm_b}=\avg{P^\pm_a,P^\pm_b}=0$ and $\eta_{ab}=\mathrm{diag}(-1,1,1)$. The composite gauge fields are
\begin{equation}
    \label{eq:Apm}
    A^\pm=u_\pm^2\,e^a P^\pm_a+\omega_\pm^a J^\pm_a\,,
\end{equation}
with field strengths $F^\pm=\dd A^\pm+(A^\pm)^2=\cT_\pm^aP^\pm_a+\cR_\pm^aJ^\pm_a$, where
\begin{equation}
    \label{eq:curv}
    \cR_\pm^a=R^a(\omega_\pm)-\frac{\Lambda_\pm}{2}\,u_\pm^4\,\epsilon^{abc}e_be_c,\quad
    \cT_\pm^a=u_\pm^2\left[T^a(\omega_\pm)+\dd\ln u_\pm^2\wedge e^a\right]\,,
\end{equation}
with $R^a(\omega)=\dd\omega^a+\frac12\epsilon^{abc}\omega_b\omega_c$ and
$T^a(\omega)=\dd e^a+\epsilon^{abc}\omega_be_c$. The action is
\begin{subequations}
\label{eq:CSaction}
\begin{align}
    I[e,\phi,\omega_{+},\omega_{-}]=\frac{k_{+}}{4\pi}\int\avg{A^+\dd A^++\tfrac23(A^+)^3}
    +\frac{k_{-}}{4\pi}\int\avg{A^-\dd A^-+\tfrac23(A^-)^3}\,,
\end{align}
where
\begin{align}
    k_\pm=\pm\frac{2\pi}{\kappa}\,.
\end{align}
\end{subequations}
Note that $k_{-}=-k_{+}$, so the difference between the CS copies is implicitly defined.

The relation to the geometric construction follows directly from the identity
\begin{equation}
    \label{eq:CSidentity}
    \avg{A^\pm\dd A^\pm+\tfrac23(A^\pm)^3}=2E_{\pm a}R^a(\omega_\pm)-\frac{\Lambda_\pm}{3}\epsilon_{abc}E_\pm^a E_\pm^b E_\pm^c-\dd(\omega_{\pm a}\wedge E_\pm^a)\,.
\end{equation}
With the levels provided in \eqref{eq:CSaction}, the first two terms are the corresponding signed first-order Einstein--Hilbert Lagrangians.

The field equations for $\omega_\pm$ are algebraic in the connection, $\cT^a_\pm=0$. Wherever $u_\pm\neq0$, they are solved by the Levi-Civita connection of $E^a_\pm$,
\begin{equation}
    \label{eq:omegapm}
    \omega_\pm^a=\omega^a(e)-2\,\epsilon^{abc}\,e_b^{\ \nu}\,\partial_\nu\ln|u_\pm|\;e_c\,,
\end{equation}
which reproduces Eq.~(2.15) of Ref.~\cite{Cardenas:2022jtz} for
$u_{+}=\cosh\phi$, $u_{-}=\sinh\phi$. Each CS form is therefore the Einstein--Hilbert action of
$\hat g^\pm_{\mu\nu}$. Substituting~\eqref{eq:omegapm} into~\eqref{eq:CSaction} yields, up to a
boundary term,
\begin{equation}
    \label{eq:reduced}
    I[e,\phi]=\frac{1}{2\kappa}\int\dd^3x\sqrt{-g}\,\Big[Q(u)\,R+8\,Q(\partial u)
    -2\big(\Lambda_{+}u_{+}^6-\Lambda_{-}u_{-}^6\big)\Big]\,,
\end{equation}
so Eq.~\eqref{eq:reduced} is therefore Eq.~\eqref{eq:twocopiesD}
restricted to a curve in field space, with $\xi_3=1/8$. The remaining field equations
follow from varying~\eqref{eq:CSaction} with respect to $e^a$ and $\phi$, and reduce to the Einstein and scalar equations of~\eqref{eq:reduced} once
Eq.~\eqref{eq:omegapm} is used. Finally, inserting Eq.~\eqref{eq:jordantype} into~\eqref{eq:reduced} gives the super-renormalizable dressed scalar field theory as two CS copies.

\subsection{Black hole thermodynamics}

We now specialize the construction of Section \ref{sec:classification} to the rotating black hole discussed in \cite{Ayon-Beato:2015ada, BravoGaete:2017dso}. To fix notations throughout this section, we set the AdS radius to $\ell=1$, and take $\theta\sim\theta+2\pi$. The Jordan frame $(g,\Phi)$ is mapped to its super-renormalizable version $(\bar{g}, \bar{\Phi})$. We further normalize the scalar fields as $x=\sqrt{\kappa \xi_3}\Phi$ and $\bar{x}=\sqrt{\kappa\xi_3}\bar{\Phi}$.

In the conventions of Ref.~\cite{BravoGaete:2017dso}, the rotating version of the super-renormalizably dressed black hole takes the form
\begin{subequations}

\begin{align}
    \dd s^2&=H^2(r)\left\{-N^2(r)F(r)\,\dd t^2
    +\frac{\dd r^2}{F(r)}
    +R^2(r)\left[\dd\theta+N^\theta(r)\,\dd t\right]^2\right\}\,,
    \label{eq:BH}
\end{align}
where
\begin{equation}
\begin{alignedat}{5}
    N^2(r)&=\frac{r^2(1-\omega^2)}{r^2-\omega^2 F(r)}\,,&\quad F(r)&=r^2-\mu r_h^2+\frac{(\mu-1)r_h^3}{r}\,,&\quad R^2(r)&=\frac{r^2-\omega^2 F\left(r\right)}{1-\omega^2}\,,\\ N^\theta(r)&=\frac{\omega\,[r^2-F(r)]}{r^2-\omega^2F(r)}\,,&\quad H(r)&=\left[1+ax(r)\right]^2\,,
\end{alignedat}
\end{equation}
and
\begin{align}
    x^2(r)=\frac{3(1-\mu)r_h}{3(1-\mu)r_h+2\mu r}\,,\quad \bar{x}(r)=\frac{x(r)+a}{1+ax(r)}\,.
\end{align}
\end{subequations}
Here, $r_h>0$ denotes the location of the event horizon, $\mu\in(0,1)$ is a dimensionless coupling parameter entering the scalar self-interaction of the conformal seed,
$\omega\in(-1,1)$ is the rotation parameter, and
$a=\tanh\chi\in(-1,1)$ parametrizes the
super-renormalizable deformation.

The CS formulation of three-dimensional gravity provides a particularly convenient framework for the study of black hole thermodynamics. Since the pioneering studies of the BTZ black hole, conserved charges, entropy, and Euclidean regularity conditions have been investigated in terms of gauge fields and boundary contributions to the action~\cite{banados1995global,carlip1995aspects,banados1998note,ba1999boundary}. Furthermore, the modular relation between distinct Euclidean gravitational configurations admits a natural description within this formalism through the exchange of cycles of the asymptotic torus and their associated holonomies~\cite{maldacena1998ads,brotz1999modular}. These constructions have subsequently been extended to higher-spin theories and to gravity coupled to scalar fields~\cite{li2013modular,Cardenas:2022jtz}. 

In the following, we investigate the thermodynamics of the rotating super-renormalizably dressed black hole directly within its CS formulation. Using the canonical formalism, we derive the conserved charges and the entropy, while the regularity conditions are determined from the holonomies of the composite connections. We extend this analysis to the associated gravitational soliton and show that the two Euclidean configurations are related by a modular transformation that admits an explicit realization in the bulk, both in the metric and in the CS formulations.

\subsubsection{Boundary term and conserved charges}

Upon decomposing the connections into their temporal and spatial components, the CS action takes the standard Hamiltonian form~\cite{banados1995global}
\begin{align}
	I_\mathrm{H}=\frac{1}{2\kappa}\int \dd t \dd^2x \epsilon^{ij}\left[\left\langle \dot{\bar{A}}_i^+ \bar{A}_j^++\bar{A}_t^+ \bar{F}_{ij}^+\right\rangle-\left\langle \dot{\bar{A}}_i^-\bar{A}_j^-+\bar{A}_t^- \bar{F}_{ij}^-\right\rangle\right] + B.
\end{align}
The variational principle requires the boundary term $B$ to be chosen such that its variation is
\begin{align}
	\label{eq:boundary}
	\delta B=-\frac{1}{\kappa}\int_{\partial \mathcal{M}}\dd t\dd\theta
		\left[\left\langle{\bar{A}_t^+\delta\bar{A}_\theta^+}\right\rangle
		-\left\langle{\bar{A}_t^-\delta\bar{A}_\theta^-}\right\rangle\right]\,.
\end{align}
For the black hole geometry \eqref{eq:BH}, we restrict ourselves to the regular, non-extremal branch. The composite gauge connections, obtained using Eq.~\eqref{eq:omegapm}, read
\begin{subequations}
	\label{eq: Gauge conections}
	\begin{align}
	\begin{split}
			\bar{A}^\pm_t&=\bar{u}_\pm^2 HN\sqrt{F}\bar{P}_0^\pm + \bar{u}_\pm^2 HRN^\theta \bar{P}_2^\pm +\left[\frac{R\sqrt{F}{N^\theta}'}{2}+N^\theta \frac{\sqrt{F}\left(\bar{u}_\pm^2HR\right)'}{\bar{u}_\pm^2 H}\right]\bar{J}_0^\pm\\ &\hspace{3cm}+\left[\frac{\sqrt{F}\left(\bar{u}^2_\pm HN\sqrt{F}\right)'}{\bar{u}_\pm^2H}-\frac{R^2N^\theta{N^\theta}'}{2N}\right]\bar{J}_2^\pm\,,
	\end{split}\\
	\bar{A}_r^\pm &= \frac{\bar{u}^2_\pm H }{\sqrt{F}}\bar{P}_1^\pm + \frac{R{N^\theta}'}{2N\sqrt{F}}\bar{J}_1^\pm\,,\\
	\bar{A}^\pm_\theta &=\bar{u}_\pm^2 HR\bar{P}_2^\pm +\frac{\sqrt{F}\left(\bar{u}_\pm^2 HR\right)'}{\bar{u}_\pm^2 H}\bar{J}_0^\pm - \frac{R^2{N^\theta}'}{2N}\bar{J}_2^\pm\,.
\end{align}
\end{subequations}
Substituting these connections into Eq.~\eqref{eq:boundary}, and using the identities $\bar u_+^2-\bar u_-^2=1 -\kappa\phi^2/8$ and $\bar u_+'\delta\bar u_+-\bar u_-'\delta\bar u_-=-\kappa\phi'\delta\phi/8$, the Euclidean boundary variation reduces to
\begin{align}
	\begin{split}
	    \delta B_\mathrm{E}
	=&2\pi\beta\bigg\{\frac{\left(8-\kappa\phi^2\right)}{8\kappa}
	\bigg[-\frac{N}{2}(H'R+HR')\delta F
	-NFR\,\delta H'
	\\
	&\hspace{-0.5cm}+\left(\frac{2H'RFN}{H}+\frac{RF'N}{2}
	+RFN'\right)\delta H-HFN\,\delta R'+H\left(\frac{F'N}{2}+FN'\right)\delta R\bigg]\\
    &\hspace{3cm}+\frac{HRN\phi\phi'}{8}\delta F
	-\frac{RFN\phi\phi'}{4}\delta H
	+\frac{HFRN\phi}{4}\delta\phi'\\
	&\hspace{0cm}-\left(\frac34 HFRN\phi'
	+\frac18 HF'RN\phi
	+\frac14 HFRN'\phi
	+\frac14 H'FRN\phi\right)\delta\phi
	-N^\theta\delta p\bigg\}\,,
	\end{split}
	\label{eq:metric-full}
\end{align}
where
\begin{equation}
	p=\frac{HR^3(8-\kappa\phi^2)(N^\theta)'}{16\kappa N}\,.
\end{equation}
This result is precisely in agreement with the minisuperspace result obtained in the metric formulation~\cite{BravoGaete:2017dso}. 

%%%%%%% Conserved charges%%%%%%%
The connections in \eqref{eq: Gauge conections} are stationary and axisymmetric. For the Killing vectors generating time translations and spatial rotations, the variation of the surface charge is given by
\begin{equation}
	\delta Q[\xi]=\frac1\kappa\int_0^{2\pi}\dd\theta
	\left[\left\langle \iota_\xi\bar A^+\delta\bar A_\theta^+\right\rangle
	-\left\langle \iota_\xi\bar A^-\delta\bar A_\theta^-\right\rangle\right]_{\infty}\,.
	\label{eq:charges}
\end{equation}
Here, $\iota_\xi$ denotes the interior product, such that $\iota_\xi \bar A^\pm=\xi^\mu \bar{A}_\mu^\pm$. 

With our sign convention for the angular shift, the mass and angular momentum are defined as
\begin{align}
	\mathcal{M}_{\mathrm{SR}}=Q[\partial_t],\qquad \mathcal{J}_{\mathrm{SR}}=-Q[\partial_\theta]\,. 
\end{align}
Evaluating the charges on the black hole solution at spatial infinity, we obtain
\begin{equation}
	\mathcal{M}_{\mathrm{SR}}=\frac{\pi\mu(1-a^2)(1+\omega^2)r_h^2}{\kappa(1-\omega^2)},\qquad
		\mathcal{J}_{\mathrm{SR}}=-\frac{2\pi\mu(1-a^2)\omega r_h^2}{\kappa(1-\omega^2)}.
\end{equation}
Both charges agree with those obtained in the metric formulation~\cite{BravoGaete:2017dso}.

\subsubsection{Thermal holonomy}

For a stationary and rotating black hole, the contractible thermal cycle is associated with the horizon generator $\xi_h=\partial_t+\Omega_h\partial_\theta$. Accordingly, in order to analyze regularity and entropy within the CS formulation, it is natural to consider the components of the gauge connections along this generator,
\begin{align}
	\bar{A}_{\xi_h}^\pm=\bar{A}_t^\pm+\Omega_h \bar{A}_\theta^\pm\,.
\end{align}
The angular velocity of the horizon is determined by the condition $N^\theta(r_h)+\Omega_h=0$, which yields $\Omega_h=-\omega$. Since $F(r_h)=0$ and the conformal factors are regular and non-vanishing at the horizon, the contraction of the composite dreibeins with $\xi_h$ vanishes there, while the spin connections contribute only through their components along the generators $\bar{J}_2^\pm$. Hence,
\begin{equation}
	\bar{A}_{\xi_h}^+\big|_{r_h}=\frac{N(r_h)F'(r_h)}2\bar J_2^+,\qquad
	\bar{A}_{\xi_h}^-\big|_{r_h}=\frac{N(r_h)F'(r_h)}2\bar J_2^-.
	\label{eq:contract}
\end{equation}
Remarkably, these components do not depend on $u_\pm$. In particular, both connections have the same coefficient multiplying their respective Lorentz generators, allowing the thermal regularity conditions of the two CS copies to be satisfied simultaneously.
\\

To analyze Euclidean regularity, we perform the analytic continuation $t=-it_\mathrm{E}$, so that the thermal identification is given by $(t_\mathrm{E},\theta)\sim(t_\mathrm{E}+\beta,\theta-i\beta\Omega_h)$. The holonomy along the thermal cycle, in the limit towards the horizon, is
\begin{align}
	\lim_{r\to r_h} \mathrm{Hol}_\beta \left(\bar A^\pm\right)=\exp \left[i\beta \eval{ \bar A^\pm_{\xi_h} }_{r_h}\right]=\exp\left[i\beta \frac{N(r_h)F'(r_h)}{2}\bar J_2^\pm\right]\,.
\end{align}
Regularity requires the holonomy to be trivial in the vector representation. Selecting a single winding yields, simultaneously for both copies,
\begin{equation}
	\beta\frac{N(r_h)F'(r_h)}{2}=2\pi\,.
	\label{eq:regularity}
\end{equation}
Using $F'(r_h)=\left(3-\mu\right)r_h$ and $N(r_h)=\sqrt{1-\omega^2}$, we obtain the black hole temperature
\begin{equation}
	T=\beta^{-1}=\frac{(3-\mu)r_h\sqrt{1-\omega^2}}{4\pi}\,.
	\label{eq:temperature}
\end{equation}
To obtain a real Euclidean section, we further continue $\omega=i\omega_{\mathrm E}$, so that the angular displacement 
along the thermal cycle is given by
\begin{equation}
    \Theta=-\beta\omega_{\mathrm E}\,.
    \label{eq:angular_displacement}
\end{equation}

\subsubsection{Entropy and the first law}

Once the thermal regularity conditions have been established, the variation of the entropy in the CS formulation is given by~\cite{Bunster:2014mua}
\begin{align}
	\delta \mathcal{S}_\mathrm{SR}=\frac{\beta}{\kappa}\int_0^{2\pi}\dd \theta \left[\left\langle \bar{A}^+_{\xi_h}\delta \bar{A}_\theta^+\right\rangle-\left\langle \bar{A}^-_{\xi_h}\delta \bar{A}_\theta^-\right\rangle\right]_{r_h}\,.
\end{align}
Since the regularity condition fixes $\beta \eval{\bar{A}_{\xi_h}^\pm}_{r_h}=2\pi \bar{J}_2^\pm$, the variation can be integrated directly, yielding
\begin{align}
	\mathcal S_{\mathrm{SR}}
    %&=\frac{\beta}{\kappa}\int_0^{2\pi}\dd\theta\left[\langle\bar A_{\xi_h}^+\bar A_\theta^+\rangle-\langle\bar A_{\xi_h}^-\bar A_\theta^-\rangle\right]_{r_h}\notag\\
	&=\frac{4\pi^2}{\kappa}H(r_h)R(r_h)
	[\bar u_+^2(r_h)-\bar u_-^2(r_h)]\,,
	\label{eq:entropy}
\end{align}
giving,
\begin{align}
	\mathcal S_{\mathrm{SR}}=\frac{8\pi^2\mu(1-a^2)r_h}
	{\kappa(3-\mu)\sqrt{1-\omega^2}},
	\label{eq:entropyfinal}\,.
\end{align}
This is in full agreement with the result obtained in the metric formulation.
\\

Having determined the thermodynamic quantities, we can establish the first law from the boundary term of the CS action. Using the expression for the conserved charges and the identity $\bar{A}^\pm_t=\bar{A}_{\xi_h}^\pm - \Omega_h \bar{A}_\theta^\pm$, together with the radial independence of the angular momentum charge, the asymptotic and horizon contributions reduce, respectively, to
\begin{align}
	\delta B_E|_\infty=\beta\delta\mathcal M_{\mathrm{SR}}\,,
	\quad \delta B_E|_{r_h}=\delta\mathcal S_{\mathrm{SR}}
	+\beta\Omega_h\delta\mathcal J_{\mathrm{SR}}\,.
\end{align}
Stationarity of the Euclidean action at fixed thermodynamic potentials then yields the first law of black hole thermodynamics directly from the Chern-Simons formulation,
\begin{align}
	\delta \mathcal{M}_\mathrm{SR}=T\delta \mathcal{S}_\mathrm{SR} + \Omega_h \delta \mathcal{J}_\mathrm{SR}\,.
\end{align}

\subsection{Gravitational soliton}

To recover the black hole entropy through a Cardy-like formula,  we now turn to its associated gravitational soliton, which  provides a natural candidate for the ground state of the hairy sector of the theory~\cite{BravoGaete:2017dso}.

We start from the static black hole solution ($\omega=0$) and perform the double Wick rotation $t\mapsto i\widetilde\theta$, $\theta\mapsto i\widetilde t$, replacing the parameter $r_h$ by $r_0$. From this point onwards, we denote the radial coordinate of the soliton by $\rho$:
\begin{equation}
	\dd\bar s^2_{\mathrm{sol}}=H_{\mathrm{sol}}(\rho)^2
	\left[-\rho^2\dd\widetilde t^2+
	\frac{\dd\rho^2}{F_{\mathrm{sol}}(\rho)}
	+F_{\mathrm{sol}}(\rho)\dd\widetilde\theta^2\right],
	\quad \widetilde\theta\sim\widetilde\theta+2\pi\,,
	\label{eq:solL}
\end{equation}
where the index $\mathrm{sol}$ stands for the soliton. The functions are defined by
\begin{align}
	F_{\mathrm{sol}}(\rho)&=\rho^2-\mu r_0^2+(\mu-1)\frac{r_0^3}{\rho}\,,\\
	H_{\mathrm{sol}}(\rho)&=(1+ax_{\mathrm{sol}}(\rho))^2\,,\quad
	x_{\mathrm{sol}}(\rho)^2=\frac{3(1-\mu)r_0}{3(1-\mu)r_0+2\mu\rho}\,.
	\label{eq:sol-functions}
\end{align}
The deformed scalar is obtained from the same relation, $\bar x_{\mathrm{sol}}=(x_{\mathrm{sol}}+a)/(1+ax_{\mathrm{sol}})$, and the factors $\bar u_{\pm,\mathrm{sol}}$ are the same functions of the scalar as in the black hole solution. We choose the composite dreibeins
\begin{align}
\begin{split}
    \bar E_{\pm,\mathrm{sol}}^0&=\bar u_{\pm,\mathrm{sol}}^2H_{\mathrm{sol}}\rho\,\dd\widetilde t\,,\\
	\bar E_{\pm,\mathrm{sol}}^1&=\frac{\bar u_{\pm,\mathrm{sol}}^2H_{\mathrm{sol}}}{\sqrt{F_{\mathrm{sol}}}}\dd\rho\,,\\
    \bar E_{\pm, \mathrm{sol}}^2&=\bar u_{\pm,\mathrm{sol}}^2H_{\mathrm{sol}}\sqrt{F_\mathrm{sol}}\dd \widetilde{\theta}\,.
\end{split}
\end{align}
The corresponding spin connections, with primes now denoting derivatives with respect to $\rho$, are
\begin{align}
\begin{split}
		\bar\omega_{\pm,\mathrm{sol}}^0&=
	\frac{\sqrt{F_{\mathrm{sol}}}(\bar u_{\pm,\mathrm{sol}}^2H_{\mathrm{sol}}\sqrt{F_{\mathrm{sol}}})'}
	{\bar u_{\pm,\mathrm{sol}}^2H_{\mathrm{sol}}}\dd\widetilde\theta\,,\\
	\bar\omega_{\pm,\mathrm{sol}}^1&=0\,,\\
	\bar\omega_{\pm,\mathrm{sol}}^2&=
	\frac{\sqrt{F_{\mathrm{sol}}}(\bar u_{\pm,\mathrm{sol}}^2H_{\mathrm{sol}}\rho)'}
	{\bar u_{\pm,\mathrm{sol}}^2H_{\mathrm{sol}}}\dd\widetilde t\,.
\end{split}
\end{align}
At this stage, the parameter $r_0$ remains undetermined. We shall fix its value through the regularity conditions on  the angular holonomies and subsequently compute the soliton  energy from the CS boundary term.

\subsection{Angular holonomy}

Unlike the Euclidean black hole, the soliton has a contractible angular cycle that shrinks as $\rho\to r_0$. In this limit, $\bar E_{\pm,\mathrm{sol},\widetilde\theta}^2\to0$, and the only surviving component of the angular connection is
\begin{equation}
	\bar A^+_{\mathrm{sol},\widetilde\theta}\big|_{r_0}
	=\tfrac12F_{\mathrm{sol}}'(r_0)\bar J_0^+\,,\quad
	\bar A^-_{\mathrm{sol},\widetilde\theta}\big|_{r_0}
	=\tfrac12F_{\mathrm{sol}}'(r_0)\bar J_0^- \,.
\end{equation}
Since the connections are independent of $\widetilde\theta$, the angular holonomy is
\begin{align}
\lim_{\rho\to r_0}\mathrm{Hol}_{\widetilde{\theta}}(\bar A^\pm_{\mathrm{sol}})
=\exp\left[-2\pi\frac{F_{\mathrm{sol}}'(r_0)}2\bar J_0^\pm\right]\,.
\end{align}
Following the same regularity criterion used for the thermal cycle of the black hole, we require the angular holonomy to correspond to a single winding, which implies
\begin{align}
	\frac{F_{\mathrm{sol}}'(r_0)}{2}=1\,.
\end{align}
Since $F_{\mathrm{sol}}'(r_0)=(3-\mu)r_0$, regularity of both connections simultaneously determines
\begin{equation}
	r_0=\frac{2}{3-\mu}.
	\label{eq:r0}
\end{equation}
The angular holonomy condition thus reproduces the regularity condition obtained by requiring the absence of a conical singularity in the metric formulation~\cite{Alkac:2024hvu}.

\subsection{Soliton energy}

After the analytic continuation $\widetilde{t}=-i\widetilde{t}_\mathrm{E}$, the asymptotic contribution to the CS boundary term is proportional to the variation of the conserved charge associated with the temporal Killing vector,
\begin{align}
	\eval{\delta B_{\mathrm{E,sol}}}_{\infty}=\beta_{\mathrm{sol}}\delta Q\left[\partial_{\widetilde{t}}\right]=
	\frac{\beta_{\mathrm{sol}}}{\kappa}\int_0^{2\pi}\dd\widetilde\theta
	\left[\langle\bar A^+_{\mathrm{sol},\widetilde t}
	\delta\bar A^+_{\mathrm{sol},\widetilde\theta}\rangle-
	\langle\bar A^-_{\mathrm{sol},\widetilde t}
	\delta\bar A^-_{\mathrm{sol},\widetilde\theta}\rangle\right]_\infty .
\end{align}
Evaluating the gauge connections of the soliton, we obtain
\begin{align}
	\delta \mathcal{M}_\mathrm{sol}=-\frac{\pi\left(1-a^2\right)}{\kappa}\delta \left(\mu r_0^2\right)\,.
\end{align}
Integrating with the same choice of reference energy as for the black hole and imposing the regularity condition obtained from the angular holonomy, $r_0 = 2/(3-\mu)$, we find
\begin{equation}
	\mathcal M_{\mathrm{sol}}=-\frac{\pi\mu(1-a^2)r_0^2}{\kappa}
	=-\frac{4\pi\mu(1-a^2)}{\kappa(3-\mu)^2},\qquad
	\mathcal J_{\mathrm{sol}}=0 .
	\label{eq:Msol}
\end{equation}
This reproduces the energy of the gravitational soliton obtained in the metric formulation. Since angular regularity eliminates the variation of the inner boundary term and the bulk contribution vanishes on-shell, the Euclidean action of the thermal soliton is determined solely by its energy,
\begin{equation}
	I_{E,\mathrm{sol}}=\beta_{\mathrm{sol}}\mathcal M_{\mathrm{sol}}.
\end{equation}

\subsection{Modular relation and Cardy entropy}

The preceding holonomy conditions determine the period of the black hole thermal cycle and the radial endpoint of the soliton. We now show that both conditions are compatible with an exchange of cycles implemented by a coordinate transformation in the bulk. To this end, we consider the real Euclidean section and keep the parameters of the theory fixed.

\subsubsection{Euclidean geometries and coordinate transformations}

The analytic continuation $t=-it_E$, $\omega=i\omega_E$ of the rotating black hole metric allows us to write
\begin{align}
	\mathrm{d}\bar{s}_{\mathrm{BH}}^2
	=H^2(r)\left[\frac{F(r)}{1+\omega_E^2}(\mathrm{d}t_E-\omega_E\mathrm{d}\theta)^2
	+\frac{\mathrm{d}r^2}{F(r)}
	+\frac{r^2}{1+\omega_E^2}
	(\mathrm{d}\theta+\omega_E\mathrm{d}t_E)^2
	\right]\,,
	\label{eq:modular_BH_metric}
\end{align}
whereas the Euclidean section of the soliton is given by
\begin{align}
	\mathrm{d}\bar{s}_{\mathrm{sol}}^2
	=H_{\mathrm{sol}}^2(\rho)\left[
	\rho^2\mathrm{d}\tilde{t}_E^2
	+\frac{\mathrm{d}\rho^2}{F_{\mathrm{sol}}(\rho)}
	+F_{\mathrm{sol}}(\rho)\mathrm{d}\tilde{\theta}^2
	\right].
	\label{eq:modular_sol_metric}
\end{align}
Since the metric functions and scalar profiles of both solutions have the same functional dependence on the dimensionless radial coordinates $r/r_h$ and $\rho/r_0$, the radial redefinition $\rho=r_0r/r_h$ implies
\begin{align}
	F_{\mathrm{sol}}(\rho)
	=\frac{r_0^2}{r_h^2}F(r),\quad
	H_{\mathrm{sol}}(\rho)=H(r),\quad
	\bar{x}_{\mathrm{sol}}(\rho)=\bar{x}(r)\,.
	\label{eq:modular_radial_functions}
\end{align}
A direct comparison of the two geometries then leads to the coordinate transformation
\begin{subequations}
\label{eq:modular_bulk_diffeomorphism}
\begin{align}
	\tilde{t}_E=-\frac{r_h}{r_0\sqrt{1+\omega_E^2}}
	(\theta+\omega_E t_E)\,,
	\quad \tilde{\theta}=\frac{r_h}{r_0\sqrt{1+\omega_E^2}}(t_E-\omega_E\theta)\,,	
\end{align}
and
\begin{align}
    \rho&=\frac{r_0}{r_h}r\,.
\end{align}
\end{subequations}
To make contact with the regularity conditions previously obtained from the CS holonomies, we rewrite the overall factor in the temporal and angular coordinate transformations as
\begin{align}
	\frac{r_h}{r_0\sqrt{1+\omega_E^2}}
	=\frac{F'(r_h)}{N(r_h)F'_{\mathrm{sol}}(r_0)}\,.
	\label{eq:modular_metric_factor}
\end{align}
The transformation \eqref{eq:modular_bulk_diffeomorphism}
reproduces the black hole metric from that of the soliton and leaves the scalar profile unchanged at corresponding points. The equivalence between the two configurations is thus established locally in the bulk, not merely at the asymptotic boundary.

\subsubsection{Exchange of cycles}

To establish the global equivalence, we consider the identifications defining the respective Euclidean tori,
\begin{subequations}
	\label{eq:modular_identifications}
	\begin{align}
		(t_E,\theta)
		&\sim(t_E+\beta,\theta+\Theta)
		\sim(t_E,\theta+2\pi),\\
		(\tilde{t}_E,\tilde{\theta})
		&\sim(\tilde{t}_E+\beta_{\mathrm{sol}},
		\tilde{\theta}+\Theta_{\mathrm{sol}})
		\sim(\tilde{t}_E,\tilde{\theta}+2\pi).
	\end{align}
\end{subequations}
Since the contractible cycles of the black hole and the soliton are the thermal and angular cycles, respectively, the coordinate transformation must induce the oriented exchange
\begin{align}
	\begin{split}
    (\beta,\Theta)&\longmapsto(0,2\pi)\,,\\
	(0,2\pi)&\longmapsto
	(-\beta_{\mathrm{sol}},-\Theta_{\mathrm{sol}})\,.
    \end{split}
	\label{eq:modular_cycle_exchange}
\end{align}
Applying the transformation~\eqref{eq:modular_bulk_diffeomorphism} to these cycles, we obtain
\begin{align}
	\beta
	&=\frac{2\pi F'_{\mathrm{sol}}(r_0)}
	{N(r_h)F'(r_h)},\qquad
	\Theta=-\omega_E\beta,
	\nonumber\\
	\beta_{\mathrm{sol}}
	&=\frac{2\pi F'(r_h)}
	{N(r_h)F'_{\mathrm{sol}}(r_0)},\quad
	\Theta_{\mathrm{sol}}
	=\omega_E\beta_{\mathrm{sol}}.
	\label{eq:modular_cycle_periods}
\end{align}
Using the regularity conditions independently derived from the CS holonomies, we find
\begin{align}
\begin{split}
	\beta
	&=\frac{4\pi}
	{(3-\mu)r_h\sqrt{1+\omega_E^2}},\qquad
	\Theta=-\omega_E\beta\,,\\
	\beta_{\mathrm{sol}}&=\frac{\pi(3-\mu)r_h}{\sqrt{1+\omega_E^2}},
	\quad
	\Theta_{\mathrm{sol}}=\omega_E\beta_{\mathrm{sol}}\,.
\end{split}
	\label{eq:modular_thermal_potentials}
\end{align}
The black hole potentials agree with the Euclidean continuation of \eqref{eq:temperature} and with \eqref{eq:angular_displacement}, whereas those of the soliton follow from the exchange of cycles~\eqref{eq:modular_cycle_exchange}.

The preceding expressions identically satisfy the relations
\begin{align}
	\beta_{\mathrm{sol}}
	=\frac{4\pi^2\beta}{\beta^2+\Theta^2}\,,\quad
	\Theta_{\mathrm{sol}}
	=-\frac{4\pi^2\Theta}{\beta^2+\Theta^2}\,.
	\label{eq:modular_potential_transformation}
\end{align}
Thus, introducing the modular parameters of the respective tori,
\begin{align}
	\tau=\frac{\Theta+i\beta}{2\pi}\,,
	\quad
	\tau_{\mathrm{sol}}
	=\frac{\Theta_{\mathrm{sol}}+i\beta_{\mathrm{sol}}}{2\pi}\,,
	\label{eq:modular_parameters}
\end{align}
we obtain precisely the modular $S$-transformation,
\begin{align}
	\tau_{\mathrm{sol}}=-\frac{1}{\tau}\,.
	\label{eq:modular_S_transformation}
\end{align}
The geometric realization of the modular transformation provides further support for the application of the Cardy formula in the scalar-haired sector~\cite{Correa:2010hf, Correa:2011dt}. Indeed, identifying the ground-state energy with the mass of the gravitational soliton and following the prescription of Ref.~\cite{BravoGaete:2017dso}, the entropy can be expressed as
\begin{align}
	\mathcal{S}_{\mathrm{Cardy}}
	=4\pi\sqrt{-\frac{\mathcal{M}_{\mathrm{sol}}}{2}\Delta_+}
	+4\pi\sqrt{-\frac{\mathcal{M}_{\mathrm{sol}}}{2}\Delta_-},
	\qquad
	\Delta_\pm=\frac{1}{2}
	(\mathcal{M}_{\mathrm{SR}}\pm\mathcal{J}_{\mathrm{SR}}).
	\label{eq:Cardy_formula}
\end{align}
Substituting the conserved charges of the black hole and the soliton energy obtained from CS theory, we find
\begin{align}
	\mathcal{S}_{\mathrm{Cardy}}
	=\frac{8\pi^2\mu(1-a^2)r_h}
	{\kappa(3-\mu)\sqrt{1-\omega^2}}
	=\mathcal{S}_{\mathrm{SR}}\,.
	\label{eq:Cardy_entropy}
\end{align}
The semiclassical entropy obtained above is thus recovered, with the additional result that the underlying modular transformation admits an explicit realization as a diffeomorphism in the bulk.

\subsubsection{Modular transformations of the connections}

The equivalence between the Euclidean black hole and thermal soliton geometries admits a direct realization in terms of the CS connections. Let $\Phi$ denote the diffeomorphism constructed in \eqref{eq:modular_bulk_diffeomorphism}, and consider the following Euclidean dreibeins for the black hole,
\begin{align}
\begin{split}
	\bar{e}_{\mathrm{BH}}^0
	&=\frac{H\sqrt{F}}{\sqrt{1+\omega_E^2}}
	(\mathrm{d}t_E-\omega_E\mathrm{d}\theta)\,,
	\\
	\bar{e}_{\mathrm{BH}}^1
	&=\frac{H}{\sqrt{F}}\mathrm{d}r\,,
	\\
	\bar{e}_{\mathrm{BH}}^2
	&=\frac{Hr}{\sqrt{1+\omega_E^2}}
	(\mathrm{d}\theta+\omega_E\mathrm{d}t_E)\,,
\end{split}
	\label{eq:modular_BH_vielbeins}
\end{align}
and for the soliton,
\begin{align}
	\bar{e}_{\mathrm{sol}}^0
	&=H_{\mathrm{sol}}\rho\,\mathrm{d}\tilde{t}_E,
	\nonumber\\
	\bar{e}_{\mathrm{sol}}^1
	&=\frac{H_{\mathrm{sol}}}{\sqrt{F_{\mathrm{sol}}}}
	\mathrm{d}\rho\,,
	\nonumber\\
	\bar{e}_{\mathrm{sol}}^2
	&=H_{\mathrm{sol}}\sqrt{F_{\mathrm{sol}}}\,
	\mathrm{d}\tilde{\theta}\,.
	\label{eq:modular_sol_vielbeins}
\end{align}
Let $\Phi$ denote the diffeomorphism defined by Eqs. \eqref{eq:modular_bulk_diffeomorphism}. Applying this coordinate transformation, we obtain
\begin{align}
	\Phi^*
	\begin{pmatrix}
		\bar{e}_{\mathrm{sol}}^0\\
		\bar{e}_{\mathrm{sol}}^1\\
		\bar{e}_{\mathrm{sol}}^2
	\end{pmatrix}
	=
	\begin{pmatrix}
		0&0&-1\\
		0&1&0\\
		1&0&0
	\end{pmatrix}
	\begin{pmatrix}
		\bar{e}_{\mathrm{BH}}^0\\
		\bar{e}_{\mathrm{BH}}^1\\
		\bar{e}_{\mathrm{BH}}^2
	\end{pmatrix}\,,
	\label{eq:modular_vielbein_rotation}
\end{align}
where $\Phi^*$ is the pullback of $\Phi$. 

The dreibeins of the two configurations are therefore related by the diffeomorphism and an internal rotation $L\in SO(3)$. Since the scalar profile is preserved under $\Phi$, this relation extends directly to the composite dreibeins,
\begin{align}
	\Phi^*\bar{E}_{\pm,\mathrm{sol}}^a
	=L^a{}_b\bar{E}_{\pm,\mathrm{BH}}^b\,.
	\label{eq:modular_composite_vielbeins}
\end{align}
The torsion-free condition $\mathcal{T}_\pm^a=0$ determines the corresponding spin connections in the region where the dreibeins are non-degenerate. Consequently, the gauge fields of the two configurations are related by
\begin{align}
\begin{split}
	\Phi^*\bar{A}_{\mathrm{sol}}^+
	&=g_+^{-1}\bar{A}_{\mathrm{BH}}^+g_+
	+g_+^{-1}\mathrm{d}g_+
    \,,
	\\
	\Phi^*\bar{A}_{\mathrm{sol}}^-
	&=g_-^{-1}\bar{A}_{\mathrm{BH}}^-g_-
	+g_-^{-1}\mathrm{d}g_-\,,
\end{split}
	\label{eq:modular_gauge_connections}
\end{align}
where $g_\pm$ represent the same internal rotation in the respective copies of the gauge group. For the choice of dreibeins above, this rotation is constant.

This equivalence implies that the holonomies along corresponding cycles belong to the same conjugacy classes. In particular, the modular exchange of cycles is realized directly at the level of the CS connections as
\begin{subequations}
\label{eq:modular_holonomy_exchange}
\begin{align}
	\operatorname{Hol}_{\beta}(\bar{A}_{\mathrm{BH}}^\pm)
	&\sim
	\operatorname{Hol}_{\tilde{\theta}}
	(\bar{A}_{\mathrm{sol}}^\pm)\,,\\
	\operatorname{Hol}_{\theta}(\bar{A}_{\mathrm{BH}}^\pm)
	&\sim
	\left[
	\operatorname{Hol}_{{\beta_{\mathrm{sol}}}}
	(\bar{A}_{\mathrm{sol}}^\pm)
	\right]^{-1}\,,
\end{align}
\end{subequations}
where $\sim$ denotes equivalence under conjugation for the cycles related by $\Phi$. 

Unlike the vacuum case, the CS connections involved here are composite and need not be flat. The above relations 
provide an explicit realization of the modular $S$-transformation 
at the level of gauge holonomies in the presence of local 
propagating degrees of freedom.

Finally, the modular relation established above allows us to verify that the on-shell Euclidean actions satisfy
\begin{align}
	I_{E,\mathrm{BH}}(\tau,\bar{\tau})=I_{E,\mathrm{sol}}\left(-\frac{1}{\tau},-\frac{1}{\bar{\tau}}\right)\,.
	\label{eq:modular_onshell_action}
\end{align}
Indeed,
\begin{align}
\begin{split}
	I_{E,\mathrm{BH}}=\beta(\mathcal{M}_{\mathrm{SR}}-\Omega_h\mathcal{J}_{\mathrm{SR}})
	-\mathcal{S}_{\mathrm{SR}}=-\frac{\pi\mu(1-a^2)}{\kappa}\beta r_h^2&=-\frac{4\pi\mu(1-a^2)}{\kappa(3-\mu)^2}\beta_{\mathrm{sol}}\\
    &=I_{E,\mathrm{sol}}\,,
	\label{eq:modular_action_matching}
\end{split}
\end{align}
where we have used the relation between the thermal potentials given in \eqref{eq:modular_thermal_potentials}.

The thermodynamic properties of the solutions, their regularity conditions, and the modular exchange of their cycles are thus all described within the CS formulation. The modular relation between the black hole and the soliton is therefore not a feature exclusive to their metric description, but is encoded in the non-flat connections themselves.

%=====================================================================
\section{Beyond two copies\label{sec:morecopies}}
%=====================================================================

The black hole and soliton discussed above illustrate the scope of the two-copy construction. However, the rigidity established in Section \ref{sec:classification} restricts the admissible scalar self-interactions. A natural question is whether this restriction can be relaxed by enlarging the auxiliary field space.

To this end, consider $N$ Einstein--Hilbert actions with signs $s_i=\pm1$, all evaluated on metrics $\hat g^i_{\mu\nu}=u_i^{4/(D-2)}g_{\mu\nu}$. Their bulk action is
\begin{equation}
    \label{eq:NCopies}
    I_N=\frac1{2\kappa}\int\dd^Dx\sqrt{-g}\left[Q_N(u)R+c_DQ_N(\partial u)-2\sum_{i=1}^Ns_i\Lambda_iu_i^{\frac{2D}{D-2}}\right]\,,
\end{equation}
where
\begin{align}
    Q_N(v)=\sum_i s_i v_i^2\,.
\end{align}
The field space now has signature $(n_{+},n_{-})$ with $n_{+}+n_{-}=N$. The matching conditions~\eqref{eq:matching} extend directly, but their solution is no longer exhausted by a single rapidity.

For example, in the conformally coupled frame, differentiation still gives $\langle u,u_{\phi\phi}\rangle = \langle u_\phi,u_{\phi\phi} \rangle=0$. The Gram determinant of $\left\{u,u_\phi\right\}$ remains $-1$. Hence these two vectors still span a nondegenerate plane of signature $(1,1)$. However, its orthogonal complement now has dimension $N-2$ and signature $(n_{+}-1,n_{-}-1)$, so $u_{\phi\phi}$ need not vanish. In the two-copy case there is no such normal direction, which is the reason for the rigidity. The following elementary example exhibits how additional copies can relax the two-copy restriction without introducing additional independent scalar fields.

\subsection{Three copies: the free and massive Klein--Gordon scalar field}

Consider signature $(1,2)$, $(s_1,s_2,s_3)=(-,+,-)$, and a constant $b>0$. For a scalar field $\phi$, let
\begin{equation}
    \label{eq:threeexample}
    u_1(\phi)=b,\qquad u_2(\phi)=b\cosh(\phi/b),\qquad u_3(\phi)=b\sinh(\phi/b)\,.
\end{equation}
These fields satisfy $Q_3(u)=0$ and $Q_3(\partial u)=-1$. For vanishing cosmological constants, Eq.~\eqref{eq:NCopies} becomes
\begin{align}
    I_3& = \frac1{2\kappa}\int\dd^Dx\sqrt{-g}\,\left[-c_D(\partial\phi)^2\right]\,,
    \label{eq:freescalar}
\end{align}
which is the free scalar action after the normalization $\Phi = \sqrt{\dfrac{c_D}{\kappa}}\phi$. It is important to stress that \eqref{eq:freescalar} cannot be achieved with two copies, because $Q(u)=0$ forces $u_{+} = u_{-}$. Thus, the third copy yields a genuine enlargement of the class of allowed scalar-tensor models within our ansatz. We can push this idea forward, keeping the signature $(-,+,-)$ and considering a generic ansatz for the field space
\begin{align}
    u_1(\phi) = f(\phi)\,,\quad u_2(\phi) = f(\phi)\cosh\left[h(\phi)\right]\,,\quad u_3(\phi) = f(\phi)\sinh\left[h(\phi)\right]\,.
\end{align}
Note that the above functions satisfy $Q_3(u) =0$ identically, while
\begin{align}
    Q_3(\partial u) = -f(\phi)^2\left[h'(\phi)\right]^2\,.
\end{align}
Thus, the choice $h' = \dfrac{1}{f}$ ensures $Q_3(\partial u)= -1$. Selecting
\begin{align}
\Lambda_1 = -\dfrac{c_D}{2}m^2\,,\quad \Lambda_2 = \Lambda_3 = 0\,,
\end{align}
and $f(\phi) = \phi^{\frac{D-2}{D}}$,
the action \eqref{eq:NCopies} exactly reduces to
\begin{align}
    I[g,\phi] &= \dfrac{1}{2\kappa}\int d^Dx\sqrt{-g}\left[ - c_D(\partial \phi)^2 - c_Dm^2 \phi^2 \right]= -\dfrac{1}{2}\int d^Dx\sqrt{-g} [(\partial \Phi)^2 + m^2\Phi^2]\,.
\end{align}
The relation between conformal transformations and modified CS actions in $D=3$ allows us to confirm that the free and massive scalar actions can be reconstructed from three copies of CS actions over the groups
\begin{align}
    \mathfrak{iso}(2,1)\oplus \mathfrak{iso}(2,1)\oplus \mathfrak{iso}(2,1)\,,
\end{align}
and
\begin{align}
    \mathfrak{so}(2,2)\oplus\mathfrak{iso}(2,1)\oplus \mathfrak{iso}(2,1)\,,
\end{align}
respectively. 

\subsection{Black hole entropy}\label{sec:entropy}

The geometric interpretation of the $N$-copy construction provides a particularly simple way to understand the entropy of black holes. Indeed, since the curvature coupling in Eq.~\eqref{eq:NCopies} is entirely controlled by the quadratic form $Q_N(u)$, one may naturally expect this quantity to determine the departure from the Bekenstein--Hawking area law.

Let us consider a stationary black hole possessing a bifurcate Killing horizon generated by $\xi$, and assume that the scalar field inherits the corresponding symmetry, $\pounds_\xi\phi=0$. Furthermore, we restrict ourselves to configurations for which the fields $u_i(\phi)$ are smooth
and nonvanishing in a neighborhood of the bifurcation surface $\mathcal H$.

Up to a covariant total derivative, the only explicit dependence of the Lagrangian in Eq.~\eqref{eq:NCopies} on the Riemann tensor arises through the nonminimal coupling $Q_N(u)R$. Consequently,
\begin{equation}
    \frac{\partial L}{\partial R_{\mu\nu\rho\sigma}}
    =
    \frac{Q_N(u)}{2\kappa}
    g^{\mu[\rho}g^{\sigma]\nu}\,,
\end{equation}
and the Wald entropy~\cite{Wald:1993nt,Iyer:1994ys} is readily obtained as
\begin{equation}
    \label{eq:SN}
    S=\frac{1}{4G}\oint_{\mathcal H}
    Q_N\left[u(\phi)\right]\,\dd A\,,
\end{equation}
where we have used $\kappa=8\pi G$ and $\dd A$ denotes the area element induced on $\mathcal H$ by the physical metric $g_{\mu\nu}$. 
The covariant total derivatives arising from the conformal transformation~\eqref{eq:Rhat} do not modify the entropy, since their contribution to the Noether charge vanishes at the bifurcation surface, provided that the fields are regular there~\cite{Jacobson:1993vj,Iyer:1994ys}.

Whenever the scalar field is constant over $\mathcal H$, $\phi|_{\mathcal{H}}= \phi_h$, Eq.~\eqref{eq:SN} reduces to
\begin{equation}
    S=\frac{A}{4G}Q_N(u_h)
    =\frac{A}{4G}\sum_{i=1}^N s_i u_i^2(\phi_h)\,,
\end{equation}
where $u_h=u(\phi_h)$. Thus, the modification of the area law is determined by the quadratic form, as expected.

This result admits a direct geometric interpretation in terms of the composite metrics $\hat g^i_{\mu\nu}=\Omega_i^2g_{\mu\nu}$, with $\Omega_i=u_i^{2/(D-2)}$. Indeed, since the conformal factors inherit the symmetry of the scalar field, one has
\begin{equation}
    \pounds_\xi\hat g^i_{\mu\nu}
    =
    \Omega_i^2\pounds_\xi g_{\mu\nu}
    +2\Omega_i\Omega_{i}' g_{\mu\nu} \pounds_{\xi}\phi =0\,.
\end{equation}
The vector $\xi$ is therefore a Killing vector of every
composite metric. Moreover, the regularity and nonvanishing of the conformal factors
ensure that all the copies share the same bifurcate Killing horizon, since
\begin{equation}
    \hat g^i_{\mu\nu}\xi^\mu\xi^\nu
    =\Omega_i^2g_{\mu\nu}\xi^\mu\xi^\nu\,.
\end{equation}
The entropy contribution associated with each Einstein--Hilbert sector is determined by the corresponding horizon area $\hat A_i$. Since the induced area elements are related
through
\begin{equation}
    \dd\hat A_i
    =\Omega_i^{D-2}\dd A
    =u_i^2\dd A,
\end{equation}
the linearity of the Noether charge with respect to the
Lagrangian yields
\begin{equation}
    S=\sum_{i=1}^N s_i\frac{\hat A_i}{4G}
    =\frac{1}{4G}\oint_{\mathcal H}Q_N(u)\,\dd A,
\end{equation}
in agreement with Eq.~\eqref{eq:SN}. Notice that this
interpretation does not require the composite metrics to
independently satisfy the Einstein equations. Rather, their
contributions follow from the decomposition of the original
scalar--tensor action into Einstein--Hilbert terms.

%=====================================================================
\section{Concluding remarks and further discussion}\label{sec:discussion}
%=====================================================================

In this work, we have investigated the reconstruction of scalar--tensor 
theories from combinations of Einstein--Hilbert actions evaluated 
on conformally related composite metrics. We have translated the problem of identifying the scalar--tensor theories admitting such a representation into a geometric problem in the auxiliary field space spanned by $N\geq 2$ conformal factors. In this direction, for a generic signature $(n_{+},n_{-})$, with $n_{+}+n_{-}=N$, we have identified an indefinite quadratic form with an $\mathrm{SO}(n_{+},n_{-})$ structure that controls the geometric representation.

Within this approach, the well-known minimally and conformally coupled scalar fields lies within the $N=2$ case, with signature $(1,1)$. The family of self-interacting potentials is uniquely determined by the field space structure. Applying this construction for the GR+CCSF case, allow us to revisit the family of super-renormalizably dressed black holes \cite{Anabalon:2012tu, Ayon-Beato:2015ada}. Our approach thus provides a geometric interpretation of these deformations and, more importantly, establishes their exhaustiveness within the two-copy ansatz under the aforementioned assumptions.

In three dimensions, our reconstruction admits a natural realization in terms of composite Chern--Simons connections. Building upon previous constructions of gravity coupled to scalar matter \cite{Cardenas:2022jtz}, we have exploited this representation to investigate the thermodynamics of the rotating super-renormalizably dressed black hole and its associated gravitational soliton. Interestingly, the conserved charges, entropy, and regularity conditions are recovered from the boundary contributions and holonomies of the composite connections, without requiring their individual flatness. 

Furthermore, along the lines of \cite{Correa:2010hf,Correa:2011dt},
we have explicitly constructed a regular bulk diffeomorphism \eqref{eq:modular_bulk_diffeomorphism} relating the Euclidean black hole and the thermal soliton, which induces the modular $S$-transformation in \eqref{eq:modular_S_transformation}. The corresponding exchange of cycles has also been realized at the level of the non-flat CS connections in \eqref{eq:modular_holonomy_exchange}. The semiclassical black hole entropy is then recovered through the Cardy-like formula using the conserved charges computed within the CS formulation.

These results lend further support to the CS realization of matter coupled to gravity in three dimensions~\cite{Cardenas:2022jtz}: the underlying construction based on two conformally related metrics goes beyond a reconstruction of the action, as it also captures the thermodynamic and modular properties of its solutions.

Posing the problem for $N>2$ makes the origin of the rigidity transparent. The additional directions in the auxiliary field space allow for nontrivial bending of the curve parametrized by the physical scalar field, without introducing additional independent scalar degrees of freedom. As explicit examples, we have demonstrated that the free and massive Klein--Gordon actions, even without an Einstein--Hilbert term, admit a reconstruction in terms of three copies, and consequently a CS realization in three dimensions. These examples establish that increasing the number of copies genuinely enlarges the class of admissible theories. We conjecture that five copies are sufficient to cast all possible theories that fit in the action \eqref{eq:generalST}. This number is not whimsical, and we support our conjecture from a dimensionality argument. Following the same steps as in Section \ref{sec:morecopies}, one can easily show that one additional copy allows us to freely adjust the self-interaction, even beyond the massless or massive cases. In other words, enlarging the field space by one (respect to the rigid case), also increases the freedom in the choice of functions by one.

An interesting direction for future research is to study the boundary conditions proposed in \cite{Henneaux:2002wm} within the composite
CS formulation. This would be interesting for two reasons. First, it would shed light on how the known asymptotic structure of the HMTZ theory, including its central charge, is mapped into the super-renormalizably dressed theory. Second, it would further test the usefulness of the CS formulation as a tool for studying asymptotic symmetries in theories of gravity coupled to matter.

Moreover, the recovery of the black hole entropy through the Cardy-like formula motivates extending the bulk/boundary correspondence to the one-loop level. In particular, it would be interesting to compare the logarithmic corrections to the Cardy-like formula with those independently computed in the bulk, e.g., by means of heat kernel techniques~\cite{Sen:2012dw}, within the same thermodynamic ensemble.

\section{Acknowledgments}

We thank Eloy Ayon--Beato, Fabrizio Canfora, Óscar Fuentealba, Mokhtar Hassaïne, Julio Oliva, Ricardo Stuardo and Jorge Zanelli for enlightening comments. This research has been partially supported by ANID FONDECYT grant N$^\circ$11260910. LG thanks the warm hospitality of Centro de Investigación y de Estudios Avanzados del Instituto Politécnico Nacional (Cinvestav).

\bibliographystyle{JHEP}
\bibliography{biblio}

\end{document}